# Ideation Before Articulation: Generative AI, Gatekeeping, and Freedom of Expression

**Yifan He**
Red Date Technology (Hong Kong) Limited
yifan.he@reddatetech.com
ORCID 0009-0005-1048-180X

---

## Abstract

*Philosophy Now* will not publish articles “improved by AI,” even when the idea is the author’s own. The rule confuses articulation with ideation: writing an idea up with having it. I argue that generative AI can change what gatekeepers may demand without any change in values, because a requirement’s legitimacy depends on what its alternatives cost. A forum with power over a consequential assessment may refuse a contribution because of its form only when that form serves the forum’s purpose. Form that serves only as a proxy must be dropped once an equally effective alternative that removes most of its burden is affordable. Polish, conventional form beyond what checking and coordination need, survived as such a proxy because reading unpolished work at volume was costly. Its cost falls hardest on writers such as non-native speakers, whatever their ideas are worth, and freedom of expression serves knowledge only if their ideas are judged. For forums that already check claims, AI can make the alternative affordable: accept non-standard writing and check the claims. Polish requirements there lose their old justification, and the gate can move from form to claims without any standard falling. For thinkers, AI lowers the bar, provided the helped text passes a fidelity test: the author holds what it says and can defend it. Where assessments matter, AI assistance as such is no ground for refusing an idea, outside three stated exceptions. A coda treats this paper, written with AI, as a case.

---

## 1. “By humans and for humans”

*Philosophy Now* tells its authors: “We do not accept articles written by AI or improved by AI. *Philosophy Now* is by humans and for humans” (Philosophy Now n.d., point 9). The rule refuses an article even when the idea is the author’s own and the AI only helped with the writing. The question is whether a forum may refuse an idea because of how it is written, or because AI helped write it. I argue that this rule is mistaken: it confuses articulation with ideation, writing an idea up with having it.

The rule also puts the human in the wrong place. In practice, “by humans” means by humans who can write a polished article unaided, or who can pay a human editor to polish it. A thinker who can do neither, because of dyslexia, a second language or no training in the genre, is denied even a judgment of an idea that is wholly theirs. The rule tracks who produced the sentences, not whose idea they carry. The idea is the human part of the article; the tool that renders it is not.

The magazine is a small outlet, and I will conclude that it may keep its rule (§5). The question matters more where people cannot easily go elsewhere. A field’s dominant journal decides whether a finding counts for hiring and funding, and a statutory planning consultation decides whether residents’ objections count at all. There the same rule would need a non-standard route beside it at the journal, and it would fail outright in the consultation (§5).

The form a forum requires acts as a *gate*: a contribution counts only once it takes that form. A gate bans nothing, yet it can leave people free to speak and unable to have their ideas count. My frame is therefore freedom of expression as a value. In United States law, freedom of speech limits governments and does not bind a magazine. Some other legal systems give it wider reach, but I claim no legal violation anywhere. Freedom of expression, in the sense used here, is the value that ideas can be expressed, heard and judged. Where that value is realized, I speak of *effective freedom of expression*. The value makes free speech worth having, and realizing it is how knowledge accumulates.

The cost of form is real and measurable. Amano et al. (2023) surveyed 908 environmental scientists. Among researchers who had published one English-language paper, those from countries with moderate English proficiency reported a median of 50.6% more time to write a paper in English than native speakers did. Between 36% and 38% of non-native speakers reported a rejection because of their English, against 14% of native speakers. These are respondents’ own attributions, so they cannot separate refusals for polish from refusals for unclear writing. The same researchers estimated that they would write faster in their first language than native speakers write in English, which suggests that the extra cost comes from writing in English, not from their thinking. Language is the best-measured instance of the gate, but not the only one, and students with dyslexia face a parallel gate (§4.3).

For authors like these, generative AI lowers the bar. It can order an argument spoken aloud, make a point’s bearing explicit and fix spelling (§7). Such help is legitimate when it passes a *fidelity test*: the author holds what the resulting text says and can defend it (§7.2). The magazine’s rule refuses faithful help and ghostwriting alike. I argue that, where assessments matter, AI assistance as such is never a ground for refusing an idea, outside three exceptions (§6.3).

Helping thinkers is only half the question, since a judgeable contribution is not thereby judged fairly: fluent form inflates judged quality (§6.1). The other half concerns what gatekeepers may demand. Gatekeepers include a journal’s reviewers and an agency reading public comments. They may demand the form readers need to check claims and fit contributions together (§6). *Polish*, conventional form beyond what checking and coordination need, has had a weaker defense. My premise is that before generative AI, reading unpolished work charitably at volume cost more than many forums could pay, so a polish requirement was a defensible second-best.

For forums that already check claims, generative AI can make the alternative to polish affordable: accept intelligible non-standard form, and check the claims (§8). A gatekeeper who adopts it moves the gate from house style to claims, and no standard falls. My main claim is that technology can change what institutions may demand without any change in values, because a requirement’s legitimacy depends on what its alternatives cost.

My contribution starts from a value: freedom of expression serves knowledge only if people with ideas can get them judged. Existing defenses of AI help are tied to particular groups or arenas. Morgan (2026) defends it as a reasonable adjustment for neurodivergent students, and Vučković (2025) defends it against restrictive policies in scientific publishing. Those defenses argue that forums should permit help, and I accept their normative core. My main contribution goes further: by lowering the cost of an alternative, AI can oblige some forums to drop requirements they could once defend (§8). Two further contributions support it. The first is a general grounding: a principle that binds any forum with power over a consequential assessment, whoever the author and whatever the field (§4.2). The second is the fidelity test (§7.2).

The paper bears on three literatures. Work on AI and authorship holds that a model cannot be an author, since it cannot assert or take responsibility for a text (van Woudenberg, Ranalli and Bracker 2024; Uebel and Hamamra 2026). The fidelity test asks a further question: when is a text that a human answers for still that human’s idea? Work on silencing and epistemic injustice locates the wrong in hearers who fail to recognize or interpret a speaker, often under conditions set by authoritative speech or shared prejudice (Langton 1993; Fricker 2007; Dotson 2012). Here the wrong lies in a rule that sets the condition of counting (§4.4). Work on techno-moral change shows that technology shifts moral norms by changing costs (Danaher and Sætra 2023), and I apply that mechanism to a normative principle (§8).

## 1.1 The argument

The argument has five steps, and the fourth is its main conclusion.

1. **Separability** (§2). Ideation can come before articulation. Some ideas are formed, and often already expressed, before they take the form a domain accepts. Putting them into that form is separate and costly work, and no one can judge an idea until it has been expressed.
2. **The Gate** (§§3–5). Forums count a contribution only once it has that form. The cost of its polish depends on education, time, language, disability and class, not on merit. A forum with power over a consequential assessment may impose such a cost only on grounds that serve its purpose.
3. **Legitimate Form** (§6). Form that serves one of four functions (checkability, coordination, form as content, or a competence the decision is about) can pass this test. Polish passes only as a cost-saving proxy while no equally effective alternative that removes most of its burden is affordable. Legitimate Form’s corollary for AI is the assistance clause (§6.3).
4. **The Moving Gate** (§§7–9). Generative AI lowers the bar for thinkers whose helped text passes the fidelity test. For gatekeepers that already check claims, it can move the gate by making the alternative to polish affordable. Where that alternative is available at reasonable cost and with fidelity, polish requirements lose their old justification.
5. **Acceleration** (§10). Judging more ideas on their merits can speed the growth of knowledge, most of all for novel ideas, if checking scales, diversity survives and access is adequate.

In prose I call the second and fourth steps the Gate thesis and the Moving Gate thesis, to keep them apart from the gate itself. Steps 2 and 3 are the premises of the main conclusion. The descriptive part of the Gate thesis depends on Separability’s distinction between an idea and its domain articulation, as do the thinker side of the Moving Gate thesis and Acceleration’s claim about novel ideas. The verdict on polish holds even if Separability fails, because it rests on polish serving none of the four functions. The Moving Gate thesis applies Legitimate Form over time, so a change in costs changes the verdict. Acceleration is a conjecture, and nothing earlier depends on it. Sections 2–6 defend the first three steps without relying on claims about what AI can do.

## 1.2 What the argument claims

The paper makes three kinds of claim, each defended in its own way.

*Normative claims* say what forums may demand: the principle in the Gate thesis, and Legitimate Form with its assistance clause. I defend the principle by an argument about what power over others must justify (§4.2), and I specify Legitimate Form under it, as the default for forums that certify or decide. I then test both against minimal pairs: thought experiments alike in every respect but one, such as two scientists whose findings are equal and whose prose is not. Principles and judgments about such cases are adjusted until they fit, which is the method of reflective equilibrium.

*Conceptual claims* draw distinctions: Separability, the definition of polish and the fidelity test. Separability says only that *some* ideas are formed before their domain articulation, so a few clear cases establish it (§2). The fidelity test is drawn from four imagined cases (§7). Part of the verdict on polish is true by definition (§6.1). The substantive claim, which could be false, is that features such as house vocabulary in fact exceed what checking and coordination require.

*Descriptive claims* concern what articulation costs and what AI can do. They rest on empirical studies, are stated conditionally with what would count against them, and include the claims Acceleration depends on (§10). No thesis rests on a single study. Claims about what AI tends to do apply to current systems, but the normative structure does not depend on any particular model.

The argument rests on one contested normative premise: power over a consequential assessment owes justification to those subject to it. Defenders of non-interference or editorial autonomy may reject it.

The paper concerns people who submit their own ideas, with help on form, to forums that assess them. It does not concern AI-originated ideas, platform moderation or legal claims against private forums, and it claims neither a right to be published nor that every idea precedes its articulation.

# 2. Separability

Separability holds that ideation can come before articulation: some ideas are formed, and often already expressed, before they take the form a domain accepts. Three terms make the claim precise. *Ideation* is the forming of an idea, often quick and implicit. *Expression* is any rendering of an idea: speech, a sketch, notes, plain words, a draft in one’s first language. *Domain articulation* is the form a forum accepts; the title uses “articulation” in this sense. **Domain articulation is a separate and costly labor, and no one can judge an idea until it has been expressed.**

## 2.1 Cases and precedents

Ramanujan is a clear case. His notebooks “contain practically no proofs at all” (Hardy 1940, 3). Hardy nonetheless judged formulae from Ramanujan’s first letter before any proofs existed: “They must be true because, if they were not true, no one would have had the imagination to invent them” (9). The demand for proof was legitimate, and others supplied the proofs, so the credit for them is theirs. The case shows only that the results existed before the form in which the field would accept them. Reichenbach’s contrast between discovery and justification marks “the well-known difference between the thinker’s way of finding this theorem and his way of presenting it before a public” (Reichenbach 1938, 6–7).

Separability is an existential claim (§1.2). The Gate thesis needs a further claim, about who bears the cost, and I make it only for polish. Its cost tracks background, not the worth of the ideas. Amano’s scientists illustrate this at the layer of language (§1). Skill at meeting the legitimate demands may correlate with the quality of the ideas, and I do not claim otherwise (§3.1). The verdict on polish therefore does not depend on how far that correlation goes (§1.1).

## 2.2 The objection from writing as thinking

The strongest objection holds that writing is thinking: it forms, tests and sharpens ideas, so help with writing may substitute for thought (Menary 2007). If so, demanding a form filters people by their ideas after all. Writing can *occasion* an idea without *constituting* it: people find ideas while writing, walking or talking, and the idea is not made of the activity that prompted it. Nor is writing the privileged way of thinking: people also think aloud, visually or with their hands.

Menary supplies a stronger view. He holds that “writing is thinking in action,” so that complex cognition integrates “neural processes, bodily processes and manipulating written sentences” (Menary 2007, 622). Three replies follow. First, his “writing” means any written vehicle (notes, formulae, drafts). That is expression, so domain articulation remains a separate cost. Second, his view undercuts the claim that writing help substitutes for thought. If cognition integrates external vehicles, thinking with tools is still the person’s thinking. That includes thinking through a dialogue with an AI, whether the person supplies the steps or examines and adopts steps the AI proposes (§7.2). Third, some ideas exist only in their domain articulation. For those, the gate does filter thought, and AI help that supplied the articulation would supply part of the idea. Such help still passes the fidelity test if the author holds and can defend the result, but it is co-contribution (§7.2).

Even so, Separability concedes that part of articulation matters. Making commitments explicit, stating a point’s bearing and giving checkable support bear on whether a claim is justified, so forums may demand them. Readers cannot supply what the author is committed to. Polish does not bear on justification, and it is the target of Legitimate Form (§6). It includes the house vocabulary and genre a point must wear. Forums may also demand articulation where it is the competence being certified, or where form is content, as in poetry.

# 3. The gate

This section defends the descriptive half of the Gate thesis (§1.1, step 2), and Sections 4 and 5 add its normative claim.

## 3.1 A social rule

Suppose the leading journal in a field announced that from next year all submissions must be in Latin. Nobody’s ideas would change, yet most of the field’s contributors could no longer have their work count. Variants bring out what kind of rule is at stake. Replace English with Mandarin, give ten years’ notice, or require English in rhyming verse. Each version is a social rule that someone chose, so each is open to a demand for justification.

The gate is the whole form a domain requires. It has legitimate demands: intelligibility, explicitness, checkability, the organization needed to follow an argument, and a shared language where translation is unaffordable. It also has polish, defined in §6.1. Meeting either part takes work, and that cost tracks background. For polish, it tracks background, not merit. Skill at meeting the legitimate demands, such as explicitness and organization, may also correlate with the quality of a person’s ideas, which is one reason forums may demand them. The gate works at three layers. *Encoding* covers grammar and spelling, which burden second-language writers and people with dyslexia, dysgraphia or limited schooling. *Framing* covers register and the house vocabulary, which burden outsiders, practitioners with tacit knowledge, and a resident who does not know the phrase “material considerations” (§6.2). *Structure* covers the organization of an argument, which burdens first-generation writers and people who think aloud or visually.

Gates come in two kinds. *Explicit requirements* include desk rejections for “English quality,” prescribed genres and “human-written only” policies. *Form-sensitive assessment* applies legitimate criteria but lets form bias the result. The second kind is harder to see, and most of the evidence below concerns it.

## 3.2 How the gate silences

Langton (2026) gives the mechanism. Following Hart (1961), she treats free speech as governed partly by empowering rules, which confer powers, and not only by rules that forbid. An empowering rule sets felicity conditions: the conditions an act must meet to count as the act it purports to be. An act that fails them is not banned but void, as a will without the required witnesses is void. Langton contrasts the structural resources her account concerns with material ones such as literacy, money or broadcast air-time (Langton 2026, §7). A form requirement makes a resource part of a rule. When a forum makes a form the condition of counting, it builds literacy into a rule, and the rule is structural.

Two things must be kept apart. Submitting a paper or a consultation response usually succeeds: the forum receives it as a submission. The form rule governs a different matter: whether a contribution counts, that is, whether the forum weighs the point in its decision. A submission refused for its form is received but void as a contribution. Unlike a void will, a refused submission can go elsewhere, which is why the wrong grows as exit narrows (§5). This differs from rejection on the merits. A contribution judged and found wanting has counted, since the forum weighed it; one refused for its form never did. Once a forum makes a form the condition of counting, the cost of that form becomes the cost of having a voice there.

Discounting is a related wrong: the forum weighs a point but gives it less weight for its form. Section 4.3 treats it separately.

# 4. Why the gate wrongs people

Consider two scientists who reach the same finding, of equal merit. One writes polished English. The other writes intelligible but non-standard English and is rejected. Then consider two native-speaking engineers with the same finding, one of them with dyslexia, and only that one is rejected. Nothing stopped either rejected contributor from speaking, so whether they were wronged, and how, needs explaining.

## 4.1 The interest and the value

People have an interest in their contributions counting. A contribution counts when the forum that decides takes it into account, instead of discarding or discounting it on grounds unrelated to the forum’s purpose. Call this the *counting interest*. Shiffrin’s thinker-based account explains why expression matters to the person who expresses (Shiffrin 2011). Many of the interests it names can be met in some venue or other, but the counting interest attaches to the forum that decides. Nor is it an interest in *uptake* as Hornsby and Langton define it: the audience’s recognition of a speech act for what it is (Hornsby and Langton 1998). A forum that reads a submission and refuses it for its form has recognized it as a submission. The forum withholds consideration. The counting interest is therefore an interest in a share of a forum’s consideration. Lazar (2024) treats the distribution of attention as a question of communicative justice, and a forum’s weighing is attention of the most consequential kind (§3.2).

The counting interest connects to freedom of expression as a value. Mill held that silencing an opinion is “robbing the human race” (Mill 1977 [1859], 229). He observed that, in silencing, “opinion ... is as efficacious as law; men might as well be imprisoned, as excluded from the means of earning their bread” (241). Mill shows that silencing can happen without law, though his concern was social stigma, not a forum’s selection rules. Extending it to private gates needs the premise of §4.2. A second, institutional premise completes the link. Posting online expresses an idea, but ideas are now tested mainly in certifying forums. Exclusion from those forums is therefore exclusion from the testing through which knowledge grows. Hayek (1945) argued that knowledge of particular circumstances is dispersed among many people. Ideas are dispersed in a similar way, so each exclusion removes a piece, and the losses add up across society.

## 4.2 The principle of justified power

**A forum with power over a consequential assessment may refuse or discount a contribution only on grounds that meet two conditions. (i) The ground serves the forum’s purpose. (ii) If the ground serves that purpose only as a proxy or a**

**cost-saver, no equally effective alternative that removes most of its burden is available at reasonable cost.** I call these conditions stages (i) and (ii). The principle is *pro tanto*: it carries weight but can be outweighed, and its weight scales with the forum’s function (§5).

Why should a private forum such as a journal owe anyone this? Anderson argues that private authority over others is a form of government. Questions of legitimacy arise “wherever some have the authority to issue orders to others, backed by sanctions” (Anderson 2017, 42). Gatekeepers do not issue orders, so applying her view to them needs an argument. Sanctions are one way authority constrains people’s options, and an assessment they cannot avoid is another. Where careers, funding or policy turn on a forum’s verdict, that verdict shapes what people can do next as surely as a sanction would. What matters, then, is the cost of exit, not the form of the constraint. The fewer other forums people can turn to, and the more their verdicts are relied on elsewhere, the closer the assessment comes to authority.

Forst supplies the standard that such authority must meet: its norms must rest on reasons that “cannot be reciprocally and generally rejected” (Forst 2012, 66). Stage (i) follows directly. If a ground has nothing to do with what people rely on the forum for, it offers no justification to those it burdens.

Stage (ii) is my own step, built on Forst’s standard. A forum that uses a proxy or a cost-saver offers those it burdens one kind of reason: the means serves the purpose more cheaply. A saving is a reason the burdened must accept only if it is proportionate to the burden it imposes. Suppose an equally effective alternative removes most of that burden. Suppose also that its added cost, counted for everyone who bears it, including reviewers and authors, is reasonable beside the burden it removes. The saving then no longer outweighs the burden, so the burdened can reject the means without rejecting the purpose. A norm its addressees can reject on such grounds fails Forst’s standard. Where a forum has further reasons for the same means, each must pass on its own. It must serve the forum’s purpose, and a saving counts only in proportion to the burden. The step has a familiar form. It matches Rawls’s third condition on regulating speech (§5) and the necessity test of proportionality analysis in constitutional law (Barak 2012, 317). It also leaves the forum room: an alternative that removes little of the burden, or one whose added cost is large, does not condemn the requirement. I call an alternative affordable when it is available at reasonable cost in this sense.

A forum’s purpose is the function that grounds its authority, such as a statutory mandate or a field’s reliance on a journal to certify findings. The forum’s self-description does not fix it. Nor may a forum define its purpose as the very trait its gate burdens. “We publish elegant prose” names such a trait, so it can serve as a purpose only at the lowest tier (§5).

## 4.3 Proxies and judgment after expression

A gate can treat a contribution in two ways: it can refuse it unread, or it can read it and discount it. A refusal for form comes before the idea is judged. Legitimate gates also refuse before judging, as when a submission is unintelligible, so this alone does not condemn a gate. Everything then depends on the ground for the refusal. Where form serves the forum’s purpose directly, that purpose justifies the refusal. Where it does not, the principle of §4.2 allows only one justification: the refusal must work as a proxy for the expected quality of the ideas it blocks. Such a proxy faces a further demand. A forum with consequential power owes individualized assessment where it is affordable. That means giving reasonable weight to relevant evidence that is reasonably available (Eidelson 2015, ch. 5; Lippert-Rasmussen 2011). For a submitted idea, the best evidence of its quality is the expressed idea itself, and the forum already has it. A refusal for form sets that evidence aside and judges by the proxy instead.

Discounting is subtler: the forum reads the idea but lets form bias its judgment, and the bias is documented. Fluent text is judged truer and its author abler (Reber and Schwarz 1999; Oppenheimer 2006). The effect reaches beyond surface errors. Even with spelling removed, students with dyslexia and equal fluid intelligence were marked lower on structure (Cohen’s $d = .61$) and readability ($d = .56$) (Tops et al. 2013).[1]

## 4.4 Disabling, not interfering

The gate wrongs people without interfering with them. Nothing stops anyone from speaking or publishing elsewhere. On a purely negative view of freedom, as “unpreventedness,” no one here is unfree (Kramer 2003), and for legal free speech I agree. The gate does something else: it disables a power, the power to have one’s contribution count. The idea that speech can be silenced by disabling it, without preventing it, comes from the account of illocutionary silencing (Langton 1993; Hornsby 1995). There, silencing works through hearers who fail to recognize what a speaker is doing, under conditions that authoritative speech can set. Here an explicit institutional rule sets the condition of success, so no hearer’s prejudice is needed (§3.2). The wrong lies in exercising that normative power over others without the justification §4.2 demands. Fricker anticipates that such a wrong can concern form. She allows that “a hermeneutical gap might equally concern not (or not only) the content but rather the form of what can be said.” On her account, a group’s “characteristic expressive style” can then be “an unfair hindrance” (Fricker 2007, 160). The refusal wrongs the speaker, and the epistemic loss falls on the forum’s audience.

[1] Tops et al. (2013) used a summary task, and Connelly et al. (2006) report a dissenting result on organization.

The gate overlaps with epistemic injustice without reducing to it. Discounting for form resembles testimonial injustice where form tracks identity, for example through accent. Testimonial injustice, however, requires a prejudice about the speaker (Fricker 2007, ch. 1), and a form rule can wrong people when it is applied without one. Hermeneutical injustice needs no prejudice either, since it is structural: a gap in shared interpretive resources (Fricker 2007, ch. 7). Dotson’s contributory injustice comes closer still. It arises when hearers, through what Pohlhaus (2012) calls willful hermeneutical ignorance, keep using structurally prejudiced resources and so thwart a speaker’s contribution (Dotson 2012). A framing gate that will not learn a plain vocabulary fits that description (§6.2). The gate adds two things. It can burden people who share no marginalized interpretive position, such as a native speaker with dyslexia. And its core wrong is a failure of justification, which holds whether or not an epistemic wrong also occurs. These accounts capture parts of the harm. This paper therefore frames the gate as a problem of justified power.

## 5. Who owes what

Who owes what depends on a forum’s function, and a precedent in Rawls shows why. Rawls states three conditions on regulating political speech. A regulation must not restrict content, and it must not impose an “undue burden” on particular groups. It must also be rationally designed, and it becomes unreasonable once less restrictive and equally effective alternatives are known and available (Rawls 1982, 73–74). These conditions protect the fair value of political liberty: its being worth roughly the same to every citizen. Because they serve that purpose, they apply directly only to state political forums. For other forums, the principle of §4.2 does the work, with a weight that varies by function. I add an incidence clause, about who bears the cost, as the counterpart of his second: grounds need stronger justification when their cost falls systematically on groups defined by background.

Two features set a forum’s tier: how consequential its assessment is, and whether those assessed can turn to another forum. A statutory planning consultation has authority over a consequential decision, and those affected cannot go elsewhere. It sits at the high tier. It must meet Legitimate Form (§6), and it owes accommodation, such as assisted channels, to those its legitimate demands still burden. A field’s dominant journal sits at the middle tier. One can publish elsewhere, but nowhere else gives an equivalent signal. Hiring and funding committees rely on that signal, so publishing elsewhere means accepting a weaker one. Exit exists, but at a cost the author did not choose. The journal’s duty is therefore weaker than at the high tier, but not absent. Such a journal must either drop requirements that fail Legitimate Form or provide a non-standard route. A small magazine sits at the low tier. It is one outlet among many, so it keeps wide discretion. At every tier, the claim is only that gates owe reasons, scaled by function.

The tiers also reflect a value on the gatekeeper’s side. Gatekeepers have expressive freedom of their own. Editorial selection is protected expression (*Miami Herald Publishing Co. v. Tornillo* 1974), and academic freedom protects disciplinary standards (Post 2012). This freedom is strongest at the low tier, where an outlet is one speaker among many. It is weakest where authority is delegated by law or comes from a dominant position: a statutory consultation is not a speaker, and a dominant journal’s academic freedom protects its standards of competence, not polish.

*Philosophy Now* is a low-tier forum. Its policy is permitted, and on my account it is still wrong. The magazine is free to adopt it, but it rests on a confusion, and others may rightly criticize it for that (cf. Waldron 1981). The confusion shows against the magazine’s own purpose, to be “by humans and for humans.” If the human part of an article is its idea, banning AI-improved prose misses that purpose whenever the idea is the author’s own. A magazine that valued human-written prose as such could name that purpose at its tier, and its rule would then be coherent. Even then, disclosure would serve readers’ interest in how a text was made, at less cost to authors.

# 6. Legitimate Form

Legitimate Form says which part of the gate a forum may keep. **A form requirement, or a form-sensitive criterion, is justified only if it serves one of four functions, directly or as a proxy, and passes stage (ii) of the principle in §4.2.** The four functions are the default for forums whose purpose is to certify or to decide, such as journals, funders and public agencies. A forum with another legitimate purpose, such as a magazine that seeks a community’s voice, is judged against that purpose under stage (i), within the limits §4.2 sets on purposes defined by a trait.

## 6.1 Four functions, and polish

Four functions can justify a demand for form. *Checkability* includes intelligibility and explicitness: a claim must be readable, and its bearing must be stated, in whatever vocabulary the author chooses. *Coordination*, including the allocation of scarce space, covers a shared language, length limits, deadlines, formats, anonymization and decorum. *Form as content* applies where a faithful paraphrase would change what is assessed, as with a poem. *Competence* applies where the decision is about a skill: a newsroom may test a reporter’s writing when hiring, though not when judging an op-ed’s argument. Coordination by a shared language can be legitimate even when its costs fall unequally. Van Parijs (2011) welcomes English as a lingua franca but argues that its native speakers ride free on everyone else’s learning. This paper’s claim is narrower: within a shared language, a forum may demand what checking requires, not native polish.

**A feature of form is polish when it is conventional beyond what checkability, including intelligibility and explicitness, or coordination requires.** The features

include spelling and grammar beyond intelligibility, prestige register, the field’s preferred terms for a point that is already relevant, and conventional structure beyond what is needed to follow the argument. The principle of §4.2 decides borderline cases. Readability is one: it partly serves intelligibility, and to that extent Legitimate Form allows it.

Outside forums where form is content or the competence assessed, polish serves none of the four functions directly. Its only link to a function is as a proxy. A polished text costs readers less to decode, and its point costs less to map onto the forum’s terms, which matters when attention is scarce. That proxy is legitimate only while it passes stage (ii) of §4.2 (§8). Its pull on assessors is measurable. In one experiment, editors improved the language of economics papers; they were told not to change content, and a check confirmed that they had not. Then 30 economists rated the edited versions 0.2 standard deviations higher than the originals. They were also 8.4 percentage points more likely to accept them for a conference, and the effect was largest for poorly written originals (Feld, Lines and Ross 2024).[2] Better language also aids readability, which is partly legitimate, so the study gives an upper bound on the pull of polish.

Two kinds of forum might seem to need polish. Expert forums may rank by disciplinary competence (Post 2012), but polish is not that competence. Communicative forums such as newspapers have a better case: reaching an audience is part of their purpose, so readability may be required of the *published* text. Legitimate Form governs the assessing stage, and editing an accepted piece for readability is the publisher’s work.

## 6.2 Framing gates

A minimal pair shows how a framing gate works. Consider two residents who object to the same proposed apartment block. One writes that it “would harm the character of the area and compromise highway safety.” The other writes that it “will ruin the street” and that “the kids won’t be safe walking to school.” Both make the same two points. Both points concern land use in the public interest, so both are material considerations: in English planning guidance, matters “relevant to making the planning decision in question” (MHCLG 2014, para. 008). Suppose a planning officer discounts the second email because it lacks planning terms. Filtering by relevance is legitimate, but the plain email’s points are relevant, so the officer has applied a framing gate. The general test is whether a reasonable assessor, reading charitably, would see in the plain version a point the author is committed to. If so, refusing the point is a framing gate.

A forum may require a point’s bearing to be stated, but it may not require the statement to use *its* vocabulary. That vocabulary is packaging, and packaging differs from construal, which is how an issue is seen. A test separates them: a rewrite changes only packaging if the author accepts the same grounds and consequences under both phrasings. Construal belongs to the idea, and a rewrite may not change it. Charitable reading bounded by fidelity is the less restrictive alternative, and an established one: courts construe the pleadings of litigants without lawyers liberally (*Haines v. Kerner* 1972). Where charitable reading was affordable, framing gates were never justified. Where volume made it unaffordable, the argument of §8 applies.

[2] Kolev, Fuentes-Medel and Murray (2019) give a pre-AI analogue (§8.4).

Not every form a forum demands is polish, however. Inventors who file without an attorney or agent abandon 76% of applications, against 35% for represented applicants, largely because of form (Gaudry 2012). Much of that form is legitimate: claims define legal scope, so precise claim language is checkability, and amendment formats are coordination rules. Legitimate Form condemns only the part of the gate that serves no function.

## 6.3 The assistance clause

**Legitimate Form has a corollary for AI, the assistance clause: AI assistance is never by itself a ground for refusing or discounting an idea.** The clause follows from the two stages of §4.2. At stage (i), the fact that a contribution was AI-assisted is not tied to any forum’s purpose. At stage (ii), AI use might serve as a proxy for two real concerns: that the text misrenders the author’s idea, or that the idea is someone else’s. Both concerns have less restrictive checks. A forum can doubt a text on its content, and the author answers for it, warranting that the text is faithful and defending it afterward (§7.2). The second concern also bears on credit, not on judgment.

Where a forum allocates credit, disclosed help may affect credit for the articulation or the idea, but never the judgment of the idea. The clause binds at the high and middle tiers. At the low tier it is a standard for criticism, not a duty: a forum there may adopt a contrary policy, but the policy lacks a good reason. Three exceptions hold at any tier: where the forum certifies the skill the help supplied, where form is content, and in formative settings, where learning a genre is the point. The clause also runs the other way: no forum may discount work for not using AI.

# 7. AI lowers the bar for thinkers

The thinker side of the Moving Gate thesis is a conditional claim. Generative AI lowers the bar for thinkers, provided the author holds what the helped text says and can defend it. AI can fix spelling, order an argument spoken aloud, make a point’s bearing explicit and put a plain point in a forum’s vocabulary. It lowers the cost of every layer of the gate (§3.1), legitimate demands included. Help that meets this condition makes an idea judgeable. Being judgeable means the forum can assess the idea, not that the idea is correct.

The condition needs a reason, and the reason comes from the interest at stake. By Separability (§2), there can be a gap between an idea and the form a forum requires. That gap makes help with form possible, but such help can also change the idea. The counting interest of §4.1 is an interest in having one’s *own* contribution taken into account. If the text says something its author does not hold, the forum judges a claim nobody made, and that interest is not served.

Cases settle when a helped text is still the thinker’s own and how to check that (§§7.1–7.2). Studies bear on whether people and tools meet the test (§7.3).

## 7.1 Four cases

The line I draw is this: AI may change *how* an idea is said, but it may not put a claim in the author’s name that the author does not hold. The four cases below are imagined. The Hedge and the Ghost are each a minimal pair, alike in every respect but one.

*The Scribe.* A scientist with a physical disability dictates a paper, and an assistant writes it down. The words on the page come from the assistant’s hand, but every claim is the scientist’s. The scientist is still the author, since having someone else write the words does not undo authorship. The help passes.

*The Hedge.* A technician’s report says a result “seems to” hold. Asked to apply “case-report style,” an AI rewrites the report twice. The first rewrite keeps “seems to”; the second changes it to “demonstrates.” The technician approves both and still thinks the result only seems to hold. The first passes and the second fails, because only the second claims more than its author holds. The technician approved both, so approval alone cannot show that a text is faithful.

The two versions of the Hedge differ in one respect: whether the words say what the author holds. The helper, the tool, the task and the approval are the same. With the Scribe, they show where the line falls. In every case someone or something else produces the words, so the line does not separate writing alone from writing with help. It separates texts that say what their authors hold from texts that do not.

*The Voice Memo.* Someone records a spoken account of a design flaw, and an AI turns it into a written proposal. Along the way it adds “therefore, the standard should be revised.” The speaker never drew that conclusion, and the proposal presents it as theirs. The help fails. The Hedge changed the strength of a claim the technician made. The Voice Memo added a new claim, at the structure layer, where an argument’s steps are ordered and its conclusions drawn. This layer carries a particular risk: models asked to make an implicit argument explicit can fill gaps in the reasoning that the person never filled. The verdict could change. Shown the added conclusion, the speaker might think it through and come to hold it and defend it. The text would then say what the speaker holds, though the step came from the AI.

*The Ghost.* Two people each present a view that a ghostwriter wrote for them, and both believe it. Asked why it holds, the first can say only that the ghostwriter said so. The second can give the reasons the text gives. The second can assert the view as their own argument. The first cannot, though they could report it as the ghostwriter’s.

The Ghost adds a requirement the other cases leave implicit. A text can say what its presenter holds and still fail if the presenter cannot stand behind it. The two people differ in one respect: whether they can give the view’s reasons. Both hold it, and neither originated it. So being able to defend a view differs both from holding it and from having originated it.

## 7.2 The fidelity test

The cases yield the fidelity test: a helped text passes when two conditions hold.

*First, the author holds what the text says, at the strength the text says it.* This condition comes from the Hedge and the Voice Memo, and it makes the text the author’s: it says what they think. A person may submit a conjecture they are unsure of, provided the text presents it as a conjecture. A text fails if it makes a claim stronger, broader or different from the one its author holds.

*Second, the author can defend what the text says.* This condition comes from the Ghost, and it makes the author answerable for the text, as asserting makes a speaker answerable to challenges (cf. Goldberg 2015). To defend a claim is to give reasons for it, at the strength the text states, when asked. A conjecture is defended by showing why it is worth considering. A claim the text presents as another’s is defended by naming its source, but a claim the text presents as the author’s own argument is defended only by giving its reasons. The two conditions are separate. A person can defend a view they do not hold, as a debater does, and can hold a view they cannot yet defend.

Both conditions apply to the author’s view at the moment they put their name to the text. A dialogue with AI often changes that view. A person may drop an idea, extend it, turn to a new one or adopt one the AI proposed. The test penalizes none of this, since changing one’s mind through discussion is how ideas improve. The text must match the view the author holds when they submit it, not the view they held before the dialogue began.

The first condition is hard to check, because people often fail to notice what a rewrite has changed (§7.3). The Hedge shows that a quick approval is not enough. A check run by the AI that produced the text shares that AI’s tendencies, so it is not enough either. The condition is checked instead by showing the author every change in the text’s commitments before they submit. The comparison runs against the author’s *prior expression*: what they said, noted or drafted before the rewrite. That record is a means of spotting changes, not a standard the text must meet. For each change, the author asks one question: do I hold this? If yes, the author’s view has moved, and the text may say so. If no, an error has been caught.

The check least affected by the rewriting AI’s own habits is a deterministic comparison of commitments. It follows fixed rules, uses no model, and lists every change in the words that carry commitments. These include modals such as “may,” quantifiers such as “all,” connectives, substituted key terms and added citations. It cannot see a change that needs no such word, such as a new claim added without a connective, a reordered argument or a substituted way of seeing an issue. Those fall to the human reader, the next check, and a model from another family serves only as a supplement. In a heavy rewrite the list also grows long and invites the cheap approval of the Hedge. The comparison serves best on modest rewrites and on the passages that carry the main claims.

A forum faces a different problem, since it cannot observe what an author holds. The two conditions divide its work. For the first, the forum relies on the author’s warrant that the text says what they hold, and the author answers for a misstatement as for any other false claim. The second can be observed. A forum may question any author about the content, as reviewers and examiners already do. The questioning must itself meet Legitimate Form: answers may be written, in the author’s first language and with help on form, and are judged on content alone. The reasons must be the author’s own. An author who cannot explain the view fails, as the first person in the Ghost does. Where the content gives grounds for doubt, a forum may also ask for the record of changes. It may not treat AI use, a detector’s score or a style statistic as a ground (§7.3).

Credit is a separate question. In *elicitive* help, the AI asks and the person supplies the steps, so the steps are the person’s own. In *completive* help, the AI supplies steps or ideas. A person may present such steps if they hold and can defend them, as the second person in the Ghost does. The help is still co-contribution. Where a forum allocates credit, the help should be disclosed (Hosseini, Resnik and Holmes 2023). Porsdam Mann et al. (2023) argue that people who use AI earn less credit for good outputs but are not spared blame for bad ones. The fidelity test fits this asymmetry: the author answers fully for what the text says, while credit for completive help is shared. Credit bears on who is acknowledged, never on whether the idea holds.

## 7.3 What the evidence shows

Whether people and tools deliver faithful help is a factual question, and the studies answer it in part, on three points.

First, approval is cheap, so the check has to be designed into tools and not left to the author’s attention. In one experiment, a third of the participants given ChatGPT reported submitting its draft unedited (Noy and Zhang 2023). Adults with dyslexia valued an AI rewriting tool, but its rewrites changed content, inventing details and dropping points (Goodman et al. 2022). A tool should therefore show the author the comparison of commitments before export, so that the author approves the text with every change visible.

Second, elicitive help appears to work. Students given an answer-giving AI raised their grades but did 17% worse once it was removed, while a tutor that gave hints one step at a time “largely mitigated” the loss (Bastani et al. 2025).

These results show that the kind of help matters. Authors choose the help they use, so responsibility falls on them: each answers for the idea and for its articulation, whatever produced the words. The originator is also best placed to see an idea misrendered, especially when a familiar concept has replaced a novel one. Opinionated models shift users’ views (Jakesch et al. 2023). A view shifted this way can pass the first condition, which is why the second matters: the author must be able to defend the view on its merits. Two further consequences follow. Where skill with these tools is uneven, the remedy is literacy and access. Because the test concerns claims and not style, a forum’s grounds for doubting authorship must be content-based (§7.2; cf. Vučković 2025).

Third, the decisive case is untested, and the strongest contrary finding does not test it. Noy and Zhang report “no clear evidence” that ChatGPT especially helps people with “strong idea-generation skills” who “struggle to effectively communicate those ideas in writing” (2023, supplement §C.2). The finding deserves weight. Participants wrote on supplied tasks, so the content was not their own. They were also professionals whose jobs already involve writing. They are not the people the thinker side is about. The study did find that ChatGPT narrowed gaps between writers, which supports the claim that AI lowers articulation costs.

## 7.4 The conclusion and its limits

The thinker side has two parts, and they have different support. The first is close to true by definition: help that passes the fidelity test makes an idea judgeable without changing whose idea it is. The second part is that today’s tools can give such help reliably, and that remains open. The cases fix the criteria but cannot show what tools do, and the studies of §7.3 measured learning and content change, not fidelity. Whether faithful help works at scale for people with ideas of their own is not yet known.

Two limits remain, and both lead to §8. AI help widens effective freedom of expression only so far as the tool’s limits, such as its content rules, are ones the forum could impose itself. A judgeable contribution is also not thereby judged fairly, since fluent form inflates judged quality (§6.1). The thinker side pays off fully only when gates check claims without rewarding fluency (§8).

# 8. AI moves the gate

**A requirement’s legitimacy depends on what its alternatives cost, so technology can strip a once-defensible requirement of its justification without any change in values**. This is the gatekeeper side of the Moving Gate thesis, and the paper’s main claim about technology. Danaher and Sætra (2023) show that technology can change moral norms by changing the costs of decisions: as an option becomes cheaper, what people treat as permitted or required can shift. Their concern is social morality, what people come to believe. I apply their mechanism to a normative principle. A principle may condemn any burden that a less restrictive alternative could avoid. A fall in that alternative’s cost then changes what the principle permits, while every value stays the same.

## 8.1 Why cost changes the verdict

The mechanism runs through stage (ii) of the principle of justified power (§4.2). Under it, a proxy or cost-saver is justified only if no equally effective alternative that removes most of its burden is affordable. Polish is such a cost-saver: it saves readers the effort of decoding a submission and mapping its points (§6.1). The less restrictive alternative is to accept plain submissions and read them charitably, working out their points. So whether a polish requirement passes stage (ii) depends on what that alternative costs.

My premise is that before generative AI, charitable reading at volume cost more than many forums could pay. Polish requirements therefore burdened people on a ground unrelated to merit, a *pro tanto* wrong that the cost of the alternative outweighed. They were a defensible second-best: the best option available while the better one cost too much. Well-resourced forums never had this defense, because they could always afford to read charitably.

AI changes what reading at volume costs. In the United Kingdom, manual analysis of consultation responses “often takes teams many months.” In an internal evaluation on a sample of 600 responses, the government’s *Consult* tool was “400 times cheaper and over 120 times quicker” than two human policy advisers (DSIT 2025). In a working paper, Downing, Pündrich and Voelcker (2026) coded more than 65,000 comment letters to the Securities and Exchange Commission (SEC) with a language model. *Consult* codes themes; it does not read each response charitably or check its claims. The evidence thus shows a fall in the cost of decoding and mapping, not of checking. That is enough to reopen stage (ii) for many forums, as §8.2 explains.

## 8.2 Moving the gate

The gatekeeper’s alternative is to accept intelligible non-standard form and check the claims. Adopting it moves the gate. Moving a gate changes what it tests, not how demanding it is. The test shifts from form to claims: from whether a submission wears the house style to whether its claims are checkable and hold. No standard falls, since the legitimate demands of §6 stay and only the proxy goes. Sorting faster does not move the gate: AI triage that sorts by fluency keeps the old test (§9).

An imagined forum, the Normalizing Journal, shows what a moved gate looks like. It does the normalizing itself: it corrects spelling and, for lay submissions, adds a map of the points relevant to the forum. Reviewers then judge the claims. The journal keeps the original and any prior expression as the record, and it measures any gap in acceptance against checked quality.

The conclusion is conditional, and its scope follows the three parts of the alternative: gatekeeper-side normalization, charitable mapping and claim-checking. AI lowers the cost of the first two, and the evidence of §8.1 bears on mapping. Checking each submission costs as much as before, which limits the conclusion less than it seems. A forum that already checks claims, as peer review does, keeps paying for checking. It will also check more, since submissions once refused for their language now reach reviewers, and that added work is a real cost. But it is the cost of judging ideas the forum had refused unjudged, which is the forum’s own purpose. The saving the polish filter offered came from not judging them, and stage (ii) weighs that saving against the burden it imposed (§4.2). For such forums the alternative can now be affordable, and keeping a polish requirement with no other route then fails stage (ii). Where a forum cannot absorb the added checking, it can triage on content, as rubrics that score claims allow (§9). Where it can do neither, AI has not changed the verdict. In every case the gatekeeper’s own rewrites must be faithful, and “equally effective” means effective at what the forum legitimately needs.

The forum may gain as well. Judging a larger pool of submissions on their claims lets the forum raise its bar on substance, if the work it once refused includes good work, a possibility §10 states as a conjecture.

Where the evidence is incomplete, the verdict is narrower: polish requirements have lost their old justification and are owed a new one. The forum must supply it, because it imposes the burden and holds the evidence about its own costs and outcomes. The claim fails if a forum’s own rewriting changes authors’ claims more often than human copy-editors do, at the volume the forum handles. The evaluations cited in §8.1 measure cost and speed, not how often rewriting changes claims, so the test remains to be run.

Lost justification does not fix a single remedy. Cheap compliance shrinks the group a polish requirement still burdens (§8.3), and a forum could serve that group through a non-standard route instead of moving its whole gate. At the middle tier either remedy can pass stage (ii), as §5 allows, provided the route judges plain submissions on their claims and does not discount them for their form (§4.3). At the high tier the requirement must itself meet Legitimate Form (§5), so the gate must move. Either way the test shifts from form to claims, for every submission or for those the route receives.

Gatekeeper-side normalization is itself a rewrite, with the same tendencies as author-side help, and models used as evaluators may favor their own outputs (Panickssery, Bowman and Feng 2024). The first condition of the fidelity test (§7.2) applies to the gatekeeper as well. It asks whether the forum’s rendering says what the author holds, and the author is the authority on that. So renderings are shown to the author, who may contest them. The version of record is the submission plus any prior expression offered, and charitable reading may not credit the author with more than the plain version says. Two rewriters in series, the author’s tool and then the forum’s, can compound errors. So the record reaches back to the prior expression, which lets the author spot changes made by either rewrite. Normalizing a submission also sends unpublished work to a model, which confidentiality norms and data-protection law may restrict. A local or contractually bound model meets that constraint at a price, and the price counts toward whether the alternative is affordable.

## 8.3 What cheap compliance leaves

An objection threatens this argument from inside. AI also lowers the cost of *complying*, through author-side help, wider access and tools built for fidelity. A polish requirement restricts people only as much as meeting it costs. If every author can polish cheaply, the requirement restricts almost no one, and dropping it gains little. The gatekeeper side must therefore rest on what cheap compliance cannot remove. Four things remain.

The first is provider dependence. If a requirement can in practice be met only through a provider’s tool, it imports that provider’s content limits. It then restricts content, which fails Rawls’s condition of content neutrality (§5). The second is a positional arms race. Where polish decides who gets scarce slots, universal polish raises the bar, and a recognizable AI style becomes a new mark that reviewers can penalize. The third is a cost that falls on non-users, since people who do not or cannot use AI are newly disadvantaged. The fourth is that polish stops serving any purpose. Once polish is universal, it no longer makes some texts cheaper to decode than others, and it signals nothing. It then fails stage (i) as well as stage (ii).

The four remainders do not apply equally at every tier. Provider dependence weighs most at the high tier, where Rawls’s condition on content applies directly (§5). The arms race arises only where polish decides who gets scarce slots, as at a dominant journal; responses to a statutory consultation do not compete for slots. The cost to non-users holds wherever AI is the cheap route to compliance, and its weight rises with the forum’s tier.

Cheap compliance therefore weakens the gatekeeper side without removing it. Two cases differ in force. If polish becomes universal, the requirement fails stage (i), but it then burdens almost no one: it is pointless, not a wrong done to anyone. If some authors still lack polish, they either cannot use AI, which is unequal access, or choose not to and meet the requirement at the old cost. That second case is not the discounting the assistance clause bars, since no one is penalized for not using AI. It is a requirement whose cost falls unevenly, and stage (ii) and the incidence clause of §5 govern it. The requirement must then be justified against the burden it leaves on those without cheap compliance, and the alternatives of §8.2 remove that burden too. At the low tier, where the principle is a standard for criticism, the argument supports criticism and imposes no duty.

The two sides of the Moving Gate thesis also impose different obligations. Author-side help obliges a gate not to penalize its use (§6.3), but never to drop a requirement. Stage (ii) concerns alternatives the forum adopts, and help that authors obtain for themselves is not one.

One group gains nothing from the gatekeeper side. The organization needed to follow an argument is a legitimate demand, so people who struggle to organize an argument must rely on the thinker side, where fidelity is hardest to secure (§7.1).

## 8.4 Testing the premise

The normative thesis is not refuted by outcomes, but its descriptive premise can fail: that current gates track polish, not merit. The Normalizing Journal shows how to test it. Take two groups of authors, such as native and non-native writers, and compare how often each group’s work is accepted. Call the difference the raw gap. Then measure the quality of all the work directly, through blinded assessors who see only normalized text and check its claims. Call this checked quality. Later results, such as citations, are observed mainly for accepted work, so they cannot serve alone. Now normalize a random half of the submissions, with the quality measures, and the features counted as polish, fixed in advance, and compare the gap in each half. Randomizing keeps changes in who submits from explaining the result. Three outcomes are possible.

1. The raw gap closes. The gate was tracking polish, and normalization removed it. This outcome supports the premise.
2. A gap remains, but it disappears once checked quality is taken into account. The groups’ work differed in quality, not only in form, so the gate was tracking merit. This outcome counts against the premise.
3. A gap remains even after checked quality is taken into account. The gate is tracking something else that it must justify, such as affiliation, identity or AI style.

Existing evidence, mostly from English-language science and grant review, fits this framework without settling it. In blinded grant review before generative AI, women’s proposals scored lower, and wording explained over half the gap (Kolev, Fuentes-Medel and Murray 2019). Grammar and readability explained about 2% of the gap.

The rest lay in framing words that did not predict later output, which is the third outcome. Reading grade level did predict output, though reviewers ignored it, so some features of form carry information about quality.

At one machine-learning conference, papers were rated lower the larger their share of authors at Chinese institutions. After ChatGPT became available, scholars in China were rated “no more harshly than the general population” (Lepp and Smith 2025). That looks like the first outcome, though most other rating changes in the study were not statistically significant. Interviewees also reported that “GPT style” had become a new marker of non-native authorship, which points to the third outcome. Removing one channel of bias does not make a gate track merit. Checking does.

# 9. Where the gate goes

Where the alternative is affordable, stage (ii) requires a gate to move from form to claims, wholly or through a non-standard route (§8.2), but moving is not automatic. When polish stops sorting submissions, a gate can move to checking, or it can move somewhere worse.

Gatekeepers rely on signals. A signal works when it costs less able candidates more effort to earn, as a degree does for employers (Spence 1973). Polish worked the same way, separating practiced writers from others. Once AI makes polish cheap for everyone, it no longer tells submissions apart (§8.3). Checking claims can replace it, but it costs effort. Affiliation and networks are cheaper, and gatekeepers may fall back on them.

Two pressures make that fallback more likely. One is volume, since AI also helps bulk submitters, and mass comment campaigns “generally contain little ‘relevant matter’” (Balla et al. 2022). The other is a limit of checking: it screens out incorrect work but does not rank correct work by significance, so packaging and reputation return as signals.

A gate can fail in five directions. First, it can fall back on attention: status and networks decide what gets read at all (Brown 2026; Lazar 2024). Second, it can turn into authenticity policing. Detectors misread non-native writing as AI-generated (Liang et al. 2023), text that “sounds like AI” is stigmatized, and some forums adopt “human-written only” rules. Third, it can pass into the provider’s tool, where guardrails become “a new form of gatekeeping” (Brandtzaeg and Wang 2026). Fourth, it can survive inside the gatekeeper’s own tools, when AI triage ranks submissions by style. Fifth, it can turn into a test of AI skill. Prompting and verifying become the new articulation skill, and that skill is distributed by schooling (Hargittai 2002). Each direction leaves a trace that can be watched. The traces are acceptance by affiliation in desk review, the use of AI detectors, providers’ refusals on the forum’s topics, triage scores that track style, and acceptance gaps by AI skill.

The gate should move to checking instead. Affiliation and networks serve a forum’s purpose only as proxies, and checking is a less restrictive alternative. A fallback on them therefore fails stage (ii) of §4.2 wherever checking is affordable. Several routes lead to checking. AI-assisted checking is one, bounded by the fidelity of the gatekeeper’s own rewrites (§8.2). Design is another: anonymized review, and rubrics that score claims and their stated significance. Such rubrics meet the limit of checking, since they let a forum rank correct work without falling back on reputation. Funded translation, writing support, assisted channels and co-authorship remain remedies that need no AI.

Moving the gate also moves costs. Charitable mapping falls on reviewers unless the forum does it itself, as the Normalizing Journal does. Reviewers are often unpaid, so the forum should bear it. Forums also bear the risk of misrendering a submission, and readers may meet normalized text. Keeping the original on record (§8.2) protects authors and readers against misrendering. A small forum need not adopt the whole alternative at once. Its minimum is to accept intelligible plain submissions and judge their claims; mapping, renderings to the author and records can scale with its resources.

I leave aside what forums owe, in the meantime, to people burdened by requirements that fail, and what the institutions that secure fair equality of opportunity owe them (Rawls 2001).

Which way gates go is partly an empirical question that this paper cannot settle; my normative claim concerns where they should go. Acceleration (§10) depends on gates moving to checking, so it inherits this uncertainty.

# 10. Implications for knowledge

Knowledge grows by accumulation (Mokyr 2002), and I offer one implication of a move to checking as a conjecture. **Acceleration** holds that judging more ideas on their merits can speed the growth of knowledge, most of all for novel ideas. Novel ideas should gain most because a field’s vocabulary, genre and structure were built for existing ideas. The more novel an idea is, the worse they fit, and the more articulation it needs.

The conjecture is conditional. Checking must scale, access must be adequate (§9), and diversity across texts must survive, since faithful texts can still converge (Doshi and Hauser 2024). Its gain is also capped by a second stage. Ideas that pass the gate can still meet reviewers’ wariness of unfamiliar content: novel proposals score lower, and novel papers are recognized later (Boudreau et al. 2016; Wang, Veugelers and Stephan 2017). Galois’s memoir shows this stage. The Paris Academy refused it in 1831 because its referees could not judge the reasoning (Poisson and Lacroix 1831; trans. Neumann 2011, 148). Liouville’s 1846 edition “filled none of the gaps,” yet the same text was recognized once readers caught up (Ehrhardt 2010, 545, my translation). AI help adds a risk of its own: it may render a novel idea as the nearest familiar concept (§7.3).

The conjecture makes one testable prediction. Under a moved gate, the share of accepted work from authors the old gate burdened should rise with no fall in checked quality. The rise should be largest for work that assessors rate as novel. If checked quality falls, or the gain is no larger for novel work, the conjecture fails. It also fails where a forum cannot accept more work, or where the extra contributions are worth less than the cost of checking them.

## 11. Coda: this paper as a case

This paper meets its own question, since it was written with the help of generative AI. It is one case, reported by its author. It therefore illustrates the argument and applies the fidelity test of §7.2, but it does not confirm the Moving Gate thesis. The records behind it are the outline versions, the dialogue logs and a revision log, available from the author on request.

The prior expression came first, mostly in the author’s native language. The author developed versions 1 to 10 of an outline with Gemini, which put the author’s ideas into a short outline. Version 10 already holds the paper’s core. Ideation can be decoupled from articulation. AI should lower the threshold without lowering the standard. Once fluent form is universal, assessors must turn from form to logic. The author has long read and written in philosophy, but without academic training in the field, so the larger part of the gate was the genre, not the language.

Much of the rest came through dialogue with Claude Opus 5.5, and the fidelity test classifies it. The principle of justified power, the tiers, the four functions, the argument from the cost of alternatives and most of the literature entered in outline versions 11 to 19. This is completive help: the AI supplied steps, which the author examined, came to hold and can defend. On the paper’s own terms it is co-contribution, and this coda discloses it.

The author did not type a word of the text. Every change, down to a single word, was made by the AI at the author’s request. The author read the full draft word by word eight times. One objection changed the paper’s central test. The drafted version compared each text with a fixed record of earlier thinking. The author rejected it because ideas keep changing in dialogue, and the two conditions of §7.2 replaced it. After every edit, a script compared the numbers, citations, quotations and cross-references of the old and new versions. That check is weaker than the comparison of commitments in §7.2, since it does not track modals or quantifiers. The human check mattered most at the sources, where it caught misplaced quotations and a figure the cited source did not contain. Table 1 summarizes the record.

**Table 1.** The record of this paper

| Measure | Count |
| --- | ---: |
| Outline versions (Gemini v1–v10, Claude v11–v19) | 19 |
| Simulated peer reviews whose findings the author weighed | 6 |
| Saved draft versions | 143 |
| Revision rounds approved by the author, each from one word to whole sections | 159 |
| Sentences written or rewritten across those rounds | about 1,410 |
| Full word-by-word reads of the draft by the author | 8 |
| Draft length, first to current (words) | 6,893 → 11,878 |
| Author’s messages in the drafting dialogue | 379 |
| Of these, deciding on proposed changes | 153 |
| Of these, checking or supplying a source or fact | 51 |
| Of these, naming a problem found in reading, or questioning and discussing the argument | 76 |
| Sentences in the current draft: unchanged, reworded, new | 63, 146, 499 |

The labor moved as well. The paper took about 35 hours of the author’s own time. About 30% went to planning and research, and about 70% to review. Writing was no longer the main cost. This mirrors the gatekeeper side of the argument: the cost of form fell, and checking claims became the work.

The case shows something narrower than the thesis: an idea from outside the field, first expressed in the author’s native language, reached a form an academic forum can assess.

## 12. Conclusion

*Philosophy Now*’s rule is permitted, since its contributors have other venues, and it is wrong in the sense of §5: open to criticism. At a field’s dominant journal the rule would need a non-standard route beside it, and in a public consultation it would fail. It confuses articulation with ideation and refuses ideas unjudged, on a ground that tracks the writer’s resources rather than the idea’s merit.

Generative AI lowers the bar for thinkers when the helped text passes the fidelity test. For forums that already check claims, it can also remove the defense polish requirements had as a second-best, provided their own rewrites are faithful.

This paper is itself one case (§11). Its core ideas took shape outside academic philosophy. Generative AI helped bring them, with further steps the author came to hold, into a form a journal can assess.

One of Amano’s respondents wrote: “If it wasn’t for the language barrier, I could have made a much greater contribution to the advance of ecology and biodiversity conservation” (Amano et al. 2023). Whether that contribution reaches judgment depends on what gatekeepers demand, and generative AI has changed what many of them may demand. Where gates move to checking, more ideas can be judged on their merits.

---

## Declarations

**Use of generative AI.** This paper was written with generative AI. Section 11 reports the tools, the process and the author’s role.

**Competing interests.** The author has no competing interests to declare.

**Funding.** This research received no funding.

**Data availability.** The outline versions, dialogue logs and revision log behind Section 11 are available from the author on reasonable request.

---

## References

Amano, T., V. Ramírez-Castañeda, V. Berdejo-Espinola, I. Borokini, S. Chowdhury, M. Golivets, J. D. González-Trujillo, F. Montaño-Centellas, K. Paudel, R. L. White, and D. Veríssimo. 2023. The manifold costs of being a non-native English speaker in science. *PLOS Biology* 21(7): e3002184. https://doi.org/10.1371/journal.pbio.3002184.

Anderson, E. 2017. *Private government: How employers rule our lives (and why we don’t talk about it)*. Princeton: Princeton University Press.

Balla, S. J., A. R. Beck, E. Meehan, and A. Prasad. 2022. Lost in the flood? Agency responsiveness to mass comment campaigns in administrative rulemaking. *Regulation & Governance* 16(1): 293–308. https://doi.org/10.1111/rego.12318.

Barak, A. 2012. *Proportionality: Constitutional rights and their limitations*. Trans. D. Kalir. Cambridge: Cambridge University Press.

Bastani, H., O. Bastani, A. Sungu, H. Ge, Ö. Kabakcı, and R. Mariman. 2025. Generative AI without guardrails can harm learning: Evidence from high school mathematics. *Proceedings of the National Academy of Sciences* 122(26): e2422633122. https://doi.org/10.1073/pnas.2422633122.

Boudreau, K. J., E. C. Guinan, K. R. Lakhani, and C. Riedl. 2016. Looking across and looking beyond the knowledge frontier: Intellectual distance, novelty, and resource

allocation in science. *Management Science* 62(10): 2765–2783. https://doi.org/10.1287/mnsc.2015.2285.

Brandtzaeg, P. B., and X. Wang. 2026. When AI speaks: User imaginaries of generative AI and freedom of expression. *AI & Society* 41(10): 9489–9503. https://doi.org/10.1007/s00146-026-03188-2.

Brown, É. 2026. Democracy needs reach: Political equality, online speech and algorithmic recommendation. *Ethical Theory and Moral Practice* 29(2): 433–449. https://doi.org/10.1007/s10677-026-10535-1.

Connelly, V., S. Campbell, M. MacLean, and J. Barnes. 2006. Contribution of lower order skills to the written composition of college students with and without dyslexia. *Developmental Neuropsychology* 29(1): 175–196. https://doi.org/10.1207/s15326942dn2901_9.

Danaher, J., and H. S. Sætra. 2023. Mechanisms of techno-moral change: A taxonomy and overview. *Ethical Theory and Moral Practice* 26(5): 763–784. https://doi.org/10.1007/s10677-023-10397-x.

Doshi, A. R., and O. P. Hauser. 2024. Generative AI enhances individual creativity but reduces the collective diversity of novel content. *Science Advances* 10(28): eadn5290. https://doi.org/10.1126/sciadv.adn5290.

Dotson, K. 2012. A cautionary tale: On limiting epistemic oppression. *Frontiers: A Journal of Women Studies* 33(1): 24–47. https://doi.org/10.5250/fronjwomestud.33.1.0024.

Downing, C., G. Pündrich, and G. Voelcker. 2026. Constituent interests in SEC rules: Evidence from voluntary comment letters. SSRN Working Paper 6717658, version of 5 May 2026.

DSIT (Department for Science, Innovation and Technology). 2025. *Consult*: Algorithmic transparency record. https://www.gov.uk/algorithmic-transparency-records/dsit-consult.

Ehrhardt, C. 2010. La naissance posthume d’Évariste Galois (1811–1832). *Revue de Synthèse* 131(4): 543–568. https://doi.org/10.1007/s11873-010-0135-y.

Eidelson, B. 2015. *Discrimination and disrespect*. Oxford: Oxford University Press.

Feld, J., C. Lines, and L. Ross. 2024. Writing matters. *Journal of Economic Behavior & Organization* 217: 378–397. https://doi.org/10.1016/j.jebo.2023.11.016.

Forst, R. 2012. *The right to justification: Elements of a constructivist theory of justice*. Trans. J. Flynn. New York: Columbia University Press.

Fricker, M. 2007. *Epistemic injustice: Power and the ethics of knowing*. Oxford: Oxford University Press.

Gaudry, K. S. 2012. The lone inventor: Low success rates and common errors associated with pro-se patent applications. *PLOS ONE* 7(3): e33141. https://doi.org/10.1371/journal.pone.0033141.

Goldberg, S. C. 2015. *Assertion: On the philosophical significance of assertoric speech*. Oxford: Oxford University Press.

Goodman, S. M., E. Buehler, P. Clary, A. Coenen, A. Donsbach, T. N. Horne, M. Lahav, R. MacDonald, R. B. Michaels, A. Narayanan, M. Pushkarna, J. Riley, A. Santana, L. Shi, R. Sweeney, P. Weaver, A. Yuan, and M. R. Morris. 2022. LaMPost: Design and evaluation of an AI-assisted email writing prototype for adults with dyslexia. In *Proceedings of the 24th International ACM SIGACCESS Conference on Computers and Accessibility (ASSETS ’22)*, 1–18. https://doi.org/10.1145/3517428.3544819.

*Haines v. Kerner*, 404 U.S. 519 (1972).

Hardy, G. H. 1940. *Ramanujan: Twelve lectures on subjects suggested by his life and work*. Cambridge: Cambridge University Press.

Hargittai, E. 2002. Second-level digital divide: Differences in people’s online skills. *First Monday* 7(4). https://doi.org/10.5210/fm.v7i4.942.

Hart, H. L. A. 1961. *The concept of law*. Oxford: Clarendon Press.

Hayek, F. A. 1945. The use of knowledge in society. *American Economic Review* 35(4): 519–530.

Hornsby, J. 1995. Disempowered speech. *Philosophical Topics* 23(2): 127–147. https://doi.org/10.5840/philtopics199523211.

Hornsby, J., and R. Langton. 1998. Free speech and illocution. *Legal Theory* 4(1): 21–37. https://doi.org/10.1017/S1352325200000902.

Hosseini, M., D. B. Resnik, and K. Holmes. 2023. The ethics of disclosing the use of artificial intelligence tools in writing scholarly manuscripts. *Research Ethics* 19(4): 449–465. https://doi.org/10.1177/17470161231180449.

Jakesch, M., A. Bhat, D. Buschek, L. Zalmanson, and M. Naaman. 2023. Co-writing with opinionated language models affects users’ views. In *Proceedings of the 2023 CHI Conference on Human Factors in Computing Systems*, 1–15. https://doi.org/10.1145/3544548.3581196.

Kolev, J., Y. Fuentes-Medel, and F. Murray. 2019. Is blinded review enough? How gendered outcomes arise even under anonymous evaluation. NBER Working Paper 25759. https://doi.org/10.3386/w25759.

Kramer, M. H. 2003. *The quality of freedom*. Oxford: Oxford University Press.

Langton, R. 1993. Speech acts and unspeakable acts. *Philosophy & Public Affairs* 22(4): 293–330.

Langton, R. 2026. Directive and empowering rules for free speech. Draft for the NYU Colloquium in Legal, Political and Social Philosophy, 10 September 2026. https://www.law.nyu.edu/sites/default/files/2026-08/Langton-Directive-and-Empowering-Rules-for-Free-Speech.pdf.

Lazar, S. 2024. Lecture II: Communicative justice and the distribution of attention. arXiv:2410.20718. Revised version forthcoming in *The Algorithmic City*, 71–138. Oxford: Oxford University Press. https://doi.org/10.1093/9780197787977.003.0003.

Lepp, H., and D. S. Smith. 2025. “You cannot sound like GPT”: Signs of language discrimination and resistance in computer science publishing. In *Proceedings of the 2025 ACM Conference on Fairness, Accountability, and Transparency (FAccT ’25)*, 3162–3181. https://doi.org/10.1145/3715275.3732202.

Liang, W., M. Yuksekgonul, Y. Mao, E. Wu, and J. Zou. 2023. GPT detectors are biased against non-native English writers. *Patterns* 4(7): 100779. https://doi.org/10.1016/j.patter.2023.100779.

Lippert-Rasmussen, K. 2011. “We are all different”: Statistical discrimination and the right to be treated as an individual. *Journal of Ethics* 15(1–2): 47–59. https://doi.org/10.1007/s10892-010-9095-6.

Menary, R. 2007. Writing as thinking. *Language Sciences* 29(5): 621–632. https://doi.org/10.1016/j.langsci.2007.01.005.

*Miami Herald Publishing Co. v. Tornillo*, 418 U.S. 241 (1974).

MHCLG (Ministry of Housing, Communities and Local Government). 2014. Determining a planning application. Planning Practice Guidance, Paragraph 008, Reference ID 21b-008-20140306; page last updated 8 April 2026. https://www.gov.uk/guidance/determining-a-planning-application.

Mill, J. S. 1977 [1859]. On liberty. In *Collected works of John Stuart Mill*, vol. XVIII, ed. J. M. Robson. Toronto: University of Toronto Press.

Mokyr, J. 2002. *The gifts of Athena: Historical origins of the knowledge economy*. Princeton: Princeton University Press.

Morgan, D. 2026. Reasonable adjustments for neurodivergent students in higher education: Generative AI, accessibility, and mediated authorship. *Disability & Society* 41(7): 1836–1856. https://doi.org/10.1080/09687599.2026.2667528.

Neumann, P. M. 2011. *The mathematical writings of Évariste Galois*. Zürich: European Mathematical Society.

Noy, S., and W. Zhang. 2023. Experimental evidence on the productivity effects of generative artificial intelligence. *Science* 381(6654): 187–192. https://doi.org/10.1126/science.adh2586.

Oppenheimer, D. M. 2006. Consequences of erudite vernacular utilized irrespective of necessity: Problems with using long words needlessly. *Applied Cognitive Psychology* 20(2): 139–156. https://doi.org/10.1002/acp.1178.

Panickssery, A., S. R. Bowman, and S. Feng. 2024. LLM evaluators recognize and favor their own generations. In *Advances in Neural Information Processing Systems* 37 (NeurIPS 2024). https://papers.nips.cc/paper_files/paper/2024/hash/7f1f0218e45f5414c79c0679633e47bc-Abstract-Conference.html.

Philosophy Now. n.d. For authors. https://philosophynow.org/for_authors. Accessed 3 December 2026. Archived at https://web.archive.org/web/20261203044704/https://philosophynow.org/for_authors.

Pohlhaus, G., Jr. 2012. Relational knowing and epistemic injustice: Toward a theory of willful hermeneutical ignorance. *Hypatia* 27(4): 715–735. https://doi.org/10.1111/j.1527-2001.2011.01222.x.

Poisson, S.-D., and S.-F. Lacroix. 1831. Report on Galois’s memoir, 4 July 1831. In Académie des sciences, *Procès-verbaux des séances de l’Académie tenues depuis la fondation de l’Institut jusqu’au mois d’août 1835*, vol. 9 (1828–1831), 660–661. Hendaye: Imprimerie de l’Observatoire d’Abbadia, 1921.

Porsdam Mann, S., B. D. Earp, S. Nyholm, J. Danaher, N. Møller, H. Bowman-Smart, J. Hatherley, J. Koplin, M. Plozza, D. Rodger, P. V. Treit, G. Renard, J. McMillan, and J. Savulescu. 2023. Generative AI entails a credit–blame asymmetry. *Nature Machine Intelligence* 5(5): 472–475. https://doi.org/10.1038/s42256-023-00653-1.

Post, R. C. 2012. *Democracy, expertise, and academic freedom: A First Amendment jurisprudence for the modern state*. New Haven: Yale University Press.

Rawls, J. 1982. The basic liberties and their priority. In *The Tanner Lectures on Human Values*, vol. 3, ed. S. M. McMurrin, 1–87. Salt Lake City: University of Utah Press.

Rawls, J. 2001. *Justice as fairness: A restatement*. Cambridge, MA: Harvard University Press.

Reber, R., and N. Schwarz. 1999. Effects of perceptual fluency on judgments of truth. *Consciousness and Cognition* 8(3): 338–342. https://doi.org/10.1006/ccog.1999.0386.

Reichenbach, H. 1938. *Experience and prediction*. Chicago: University of Chicago Press.

Shiffrin, S. V. 2011. A thinker-based approach to freedom of speech. *Constitutional Commentary* 27(2): 283–307. https://doi.org/10.24926/26390742.2189.

Spence, M. 1973. Job market signaling. *Quarterly Journal of Economics* 87(3): 355–374. https://doi.org/10.2307/1882010.

Tops, W., C. Callens, E. Van Cauwenberghe, J. Adriaens, and M. Brysbaert. 2013. Beyond spelling: The writing skills of students with dyslexia in higher education. *Reading and Writing* 26(5): 705–720. https://doi.org/10.1007/s11145-012-9387-2.

Uebel, M., and B. Hamamra. 2026. Authorship after generative AI: Distributed creativity and relational responsibility. *Philosophy & Technology* 39(3): 152. https://doi.org/10.1007/s13347-026-01170-w.

Van Parijs, P. 2011. *Linguistic justice for Europe and for the world*. Oxford: Oxford University Press.

van Woudenberg, R., C. Ranalli, and D. Bracker. 2024. Authorship and ChatGPT: A conservative view. *Philosophy & Technology* 37(1): 34. https://doi.org/10.1007/s13347-024-00715-1.

Vučković, A. 2025. In defence of LLM-based tools in scientific writing: Epistemic and ethical considerations of LLM-restrictive publishing policies. *Edukacja Filozoficzna* 79: 117–139. https://doi.org/10.14394/edufil.2025.0006.

Waldron, J. 1981. A right to do wrong. *Ethics* 92(1): 21–39. https://doi.org/10.1086/292295.

Wang, J., R. Veugelers, and P. Stephan. 2017. Bias against novelty in science: A cautionary tale for users of bibliometric indicators. *Research Policy* 46(8): 1416–1436. https://doi.org/10.1016/j.respol.2017.06.006.